\documentclass[twocolumn]{aastex63}
\usepackage[utf8]{inputenc}
\usepackage{natbib}
\usepackage{color}
\usepackage{textcomp}
\usepackage{graphicx}
\usepackage{rotating}
\usepackage{hyperref}
\usepackage{mathrsfs}
\usepackage{amsmath}
\usepackage{amssymb}
\usepackage{gensymb}
\usepackage{subfigure}
\usepackage[version=4]{mhchem}

\hypersetup{
    pdftitle={Data-constrained magnetohydrodynamic simulation of magnetic flux rope eruption under solar wind background},
    pdfauthor={Yihua Li, Yang Guo, Guoyin Chen, Jinhan Guo, Hao Wu, Li Feng, M. D. Ding, Rony Keppens},
    colorlinks=true,
    linkcolor=blue,
    citecolor=blue,
    urlcolor=blue
}
\journalinfo{Preprint}
\begin{document}
\title{Data-constrained magnetohydrodynamic simulation of magnetic flux rope eruption under solar wind background}

\author[0009-0003-0312-2513]{Yihua Li}
\affil{School of Astronomy and Space Science and Key Laboratory of Modern Astronomy and Astrophysics, Nanjing University, Nanjing 210023, China}
\affil{Centre for mathematical Plasma Astrophysics, Department of Mathematics, KU Leuven, Celestijnenlaan 200B, B-3001 Leuven, Belgium}

\author[0000-0002-9293-8439]{Yang Guo}
\affil{School of Astronomy and Space Science and Key Laboratory of Modern Astronomy and Astrophysics, Nanjing University, Nanjing 210023, China} \email{guoyang@nju.edu.cn}

\author[0000-0001-9610-0433]{Guoyin Chen}
\affil{School of Astronomy and Space Science and Key Laboratory of Modern Astronomy and Astrophysics, Nanjing University, Nanjing 210023, China}
\affil{Rosseland Centre for Solar Physics, University of Oslo, Oslo, Norway}

\author{Jinhan Guo}
\affiliation{State Key Laboratory of Solar Activity and Space Weather, School of Aerospace, Harbin Institute of Technology, Shenzhen 518055, China}
\affil{Centre for mathematical Plasma Astrophysics, Department of Mathematics, KU Leuven, Celestijnenlaan 200B, B-3001 Leuven, Belgium} 

\author{Hao Wu}
\affil{State Key Laboratory of Solar Activity and Space Weather, School of Aerospace, Harbin Institute of Technology, Shenzhen 518055, China}

\author{Li Feng}
\affil{Key Laboratory of Dark Matter and Space Astronomy, Purple Mountain Observatory, Chinese Academy of Sciences, Nanjing 210023, People’s Republic of China}

\author{M. D. Ding}
\affil{School of Astronomy and Space Science and Key Laboratory of Modern Astronomy and Astrophysics, Nanjing University, Nanjing 210023, China} 

\author[0000-0003-3544-2733]{Rony Keppens}
\affil{Centre for mathematical Plasma Astrophysics, Department of Mathematics, KU Leuven, Celestijnenlaan 200B, B-3001 Leuven, Belgium}

\begin{abstract}
The solar wind plays an important role in shaping the coronal environment, influencing its magnetic configuration, thermodynamic properties, and large-scale plasma flows. This coupled magnetic and plasma environment provides the ambient conditions for solar eruptions and their subsequent evolution. Using a recently developed solar wind model for the inner corona implemented in the Message Passing Interface Adaptive Mesh Refinement Versatile Advection Code (MPI-AMRVAC) framework, we perform an observational data constrained three-dimensional magnetohydrodynamic simulation of a quiescent filament eruption. The filament is modeled with a Regularized Biot-Savart Laws (RBSL) magnetic flux rope embedded in a pseudo-streamer configuration, and the global coronal background is constructed from real-time magnetograms under solar-wind conditions. This model provides a unified and high-resolution description of the filament, the surrounding corona, and the overlying large-scale environment. We analyze the kinematics, thermodynamics, and topological evolution of this filament eruption. Comparative simulations highlight the dominant role of the ambient magnetic field in affecting the early eruption kinematics, with a comparatively moderate direct influence expected from the solar wind flow. The results further illustrate the importance of accounting for solar wind effects in establishing the pre-eruptive coronal environment.
\end{abstract}

\section{Introduction} 
\label{sec:intro}
The solar wind plays a fundamental role in both the solar corona and the heliosphere \citep{Parker1958solarwind, Verscharen2019lrspSW_multiple,Richard2018LRSPsolarwind}. It continuously carries plasma and energy from the Sun into the interplanetary space and establishes the large-scale background of the heliosphere \citep{Cranmer2017SSRvAmbientSolarWind,Verscharen2019lrspSW_multiple}. As the wind forms the natural expansive extension of the solar corona, the solar wind also influences the coronal magnetic field, thermodynamic properties of the corona, and large-scale structure of the solar atmosphere \citep{Schwenn2006LRSPSpaceWeather}. The solar wind therefore forms a physical connection between the low corona and the heliosphere and is essential for understanding the evolution of coronal magnetic structures and solar eruptive activity \citep{Verscharen2019lrspSW_multiple}.

The interaction between the solar wind and the coronal magnetic field produces a variety of multiscale structures in the solar corona \citep{Verscharen2019lrspSW_multiple}. The expansion of plasma along magnetic field lines separates the corona into open magnetic regions, namely coronal holes \citep{Cranmer2009LRSPCoronalHoles}, which allow plasma to escape into interplanetary space, and closed magnetic regions, where plasma remains confined by coronal loops \citep{Neu&Snyder1966JGR2solarwind}. These large-scale magnetic structures are closely related to the formation of fast and slow solar wind streams. Moreover, helmet streamers and pseudo-streamers form important components of the solar-wind-shaped corona \citep{habbal2021ApJTSE, antiochos2011solarwind, Pellegrin2023PStreamer, Chitta2023NatAs}. Understanding these structures and their connection with the solar wind requires models that simultaneously resolve both the magnetic topology and the plasma state of the corona. Various approaches have been developed for this purpose, including analytic or semi-empirical descriptions of the ambient solar wind \citep{Wang1990WSA,Arge200WSA,Cranmer2004lambertPKSW} and magnetohydrodynamic (MHD) relaxation methods \citep{keppens1999polytropic, mikic1999mhd, antiochos2011solarwind, Gombosi2018LRSPmodeling} that construct steady coronal solutions under the influence of solar wind outflows. Representative global MHD models include
the coronal model constrained by observed temperature maps
\citep{Hayashi2006GlobalCorona}, CESE-based models of the ambient
solar wind \citep{Feng2011HybridSolarWind,Yang2011SolarMinimum} and following CMEs from realistic active-region source configurations into the heliosphere \citep{Jiang2026CMEModeling},
the Alfv\'en Wave Solar Model (AWSoM), which uses Alfv\'en-wave
turbulence to heat the corona and accelerate the solar wind
\citep{van2010awsom,Van2014AWSoM}, the Coolfluid Corona Unstructured
(COCONUT) model, whose domain extends from $1\,R_\odot$ to 0.1 AU
\citep{kuzma2023coconut,perri2022coconut1,perri2023coconut2},
and the Magnetohydrodynamic Algorithm outside a Sphere (MAS)
\citep{mikic1999mhd,Riley2011GlobalMHD,Lionello2023MAS,Downs2025Science}.

Coronal mass ejections (CMEs) have been widely studied using MHD simulations, which provide an effective framework for investigating the initiation and evolution of magnetic flux ropes (MFRs) and filaments. However, many numerical studies adopt relatively idealized background coronal environments. In such models, the background magnetic field is commonly represented by a potential field or a nonlinear force-free field \citep{guo2017review, fan2016modeling, Torok2005ApJkinkMFR, Aulanier2010ApJMFR}, while the plasma atmosphere is typically described by a simplified stratified profile, with or without additional MHD relaxation \citep{Fan2007ApJMFReruption, guo2023MFRbirth-death}. These treatments are useful for examining the intrinsic evolution of erupting structures, but they do not include a self-consistent solar wind and therefore have limited ability to describe the interaction between erupting structures and the ambient solar wind \citep{jin2017chromo2auCME,fan2022improved}, which may influence the eruption dynamics and the subsequent evolution of CMEs.

The global coronal background, particularly the self-consistent steady-state solar wind, can significantly affect simulation results within several solar radii. Incorporating the solar wind into large-scale MFR eruption simulations improves the reproduction of CME kinematics and morphology \citep{fan2016modeling,fan2022improved}. In particular, the ambient solar wind modulates the propagation of CMEs through the middle and high corona and into the heliosphere, leading to changes in their velocity and overall kinematic evolution \citep{Cai2025MHDmodeling}. Moreover, the large-scale coronal and heliospheric magnetic structures, such as the heliospheric current sheet (HCS), coronal holes, and the distribution of closed magnetic fields, can further influence the morphology of CMEs, producing deflection and rotation toward the large-scale HCS \citep{linan2023self, linan2024cme, fan2022improved}. These results demonstrate that incorporating a realistic solar wind background is important for understanding the physical evolution of solar eruptions \citep{jin2017chromo2auCME}.

The Message Passing Interface Adaptive Mesh Refinement Versatile Advection Code (MPI-AMRVAC) framework \citep{xia2018mpi, rony2023mpi} provides a flexible platform for MHD simulations with adaptive mesh refinement (AMR) and high-order numerical schemes, which are crucial in efficiently simulating both the large-scale and fine structures. It has been widely used to study various solar eruptive phenomena, including flare studies with non-thermal feedback \citep{Ruan2020CME}, MFR eruptions \citep{guo2023MFRbirth-death, guo2024rbsl}, as well as prominence formation and evolution through thermal instability in coronal magnetic structures \citep{Rony2025LRSPplasma, Chen2025ApJFilament}. Based on this framework, our previous work \citep{Li2026Global} developed a solar wind model that reproduces the plasma and magnetic environment of the middle and lower corona and produces a steady-state solar wind solution constrained with observations. This model provides a physically consistent background for investigating the interaction between eruptive magnetic structures and the ambient solar wind.

Building on this solar wind background model, in this work, we perform a data-constrained MHD simulation of an observed quiescent filament eruption. The simulation allows us to investigate the physical mechanisms that control the rise and eruptive kinematics of the filament within $1\text{--}3.5~R_\odot$ in a realistic coronal environment. This work is organized as follows. In Section~\ref{sec:observation}, we describe the observations of this filament eruption. In Section~\ref{sec:MHD}, we present the numerical setup of the MHD simulation, including the relaxation of the solar wind background in Section~\ref{sec:solar wind background}, the methods used to embed the eruptive filament and its material in Section~\ref{sec:filament}, and the governing equations, boundary conditions, and numerical schemes adopted in the model in Section~\ref{sec:MHD simulation}. The simulation results are shown in Section~\ref{sec:results}, where we analyze the eruption process in Section~\ref{sec:results:eruption}, the kinematics in Section~\ref{sec:results:kinematics} and the magnetic topology in Section~\ref{sec:results:topology}. Finally, Section~\ref{sec:discussions} summarizes the main results and discusses the advantages and possible future improvements of the present MHD simulation. 

\section{Observations} 
\label{sec:observation}
In this study, the MHD simulation is inspired by a quiescent filament eruption event on 2023 April 29, which occurred in a quiet-Sun region with weak photospheric magnetic field near the east limb of the disk. The Solar TErrestrial RElations Observatory (STEREO) and the Solar Dynamics Observatory (SDO) captured the initial stage of its rise. LASCO C2 observed a faint CME associated with this eruption at 13:48 UT.

\begin{figure*}
    \centering
    \includegraphics[width=\textwidth]{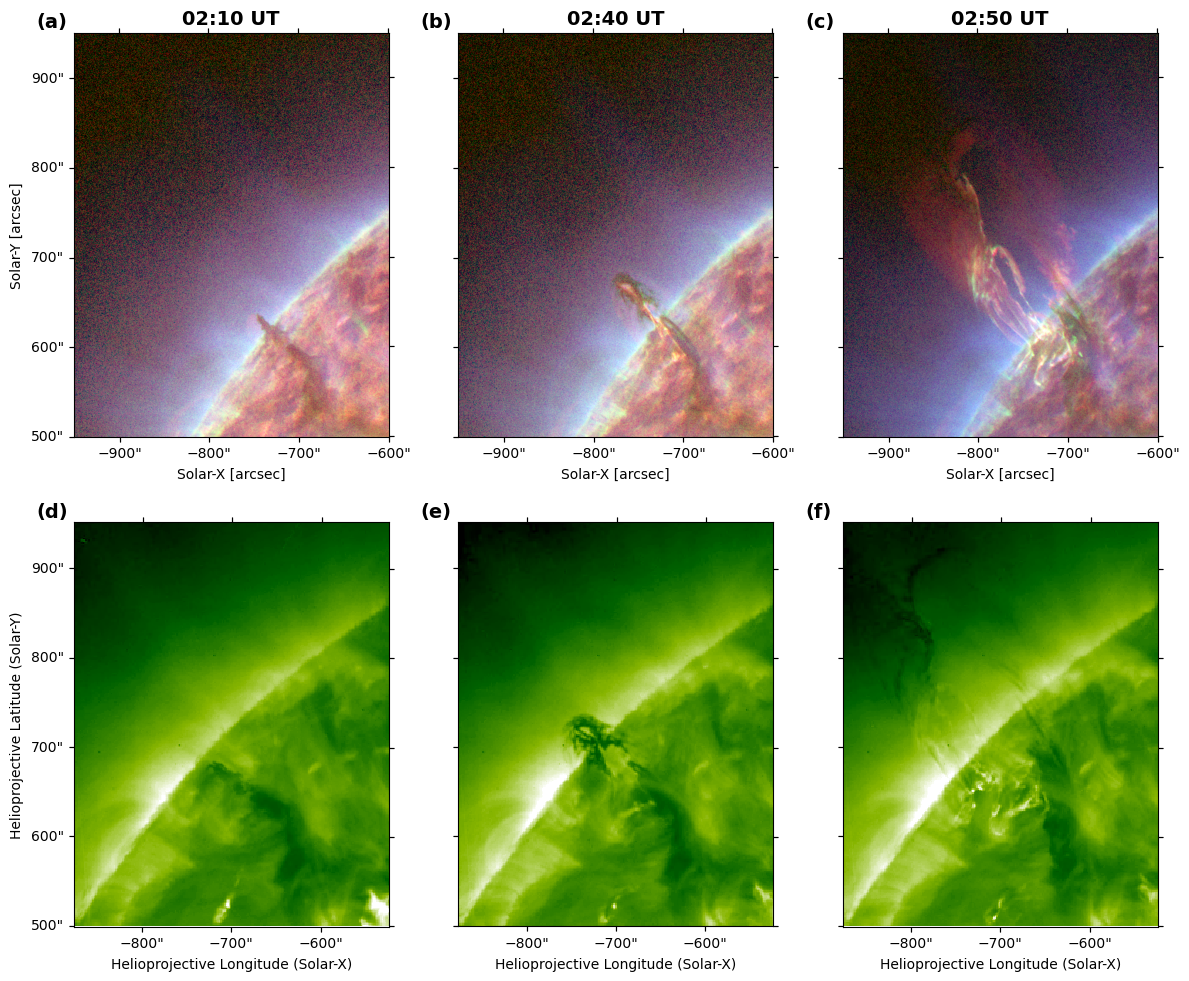}
    \caption{Observations of the erupting filament in multiple instruments. (a), (b), (c) SDO/AIA composite images at 02:10, 02:40, and 02:50~UT, respectively. Red shows 304~\AA, green shows 131~\AA, and blue shows 193~\AA. (d), (e), (f) observations of STEREO/EUVI 195 \AA.  }
    \label{fig:observations}
\end{figure*}

The eruption process is shown in Figure~\ref{fig:observations}. The filament is located close to the eastern limb of the Sun, with two weak but identifiable footpoints, and the main body of the filament is also well defined. Figures~\ref{fig:observations} (a), (b), and (c) show the eruptive configuration of the filament observed by the Atmospheric Imaging Assembly (AIA) on board SDO at 02:10 UT, 02:40 UT, and 02:50 UT, respectively. Here we use a composite image constructed from the AIA 131 Å, 193 Å, and 304 Å channels. The red color corresponds to the relatively cooler coronal structures seen in 304 Å, while blue and green correspond to 193 Å and 131 Å, respectively. It is noted that as the filament rises to a higher altitude during the eruption in Figure~\ref{fig:observations}(c), both relatively cool and hot filament material are ejected, indicating that this is a successful filament eruption. In Figures~\ref{fig:observations}(d), (e), and (f), we show the evolution of the filament eruption observed by the Extreme Ultraviolet Imager (EUVI) on board STEREO-A at 195 Å at 02:10 UT, 02:40 UT, and 02:50 UT, respectively. From the STEREO perspective, the filament appears closer to the solar disk center, which allows a clearer identification of the filament footpoints and the direction of the eruption. The filament is ejected approximately along the radial direction.

In this study, we primarily use the daily updated synchronic frames\footnote{\url{http://jsoc.stanford.edu/HMI/LOS_Synoptic_charts.html}} derived from the Helioseismic and Magnetic Imager \citep[HMI;][]{2012SoPhHMI} on board SDO to construct the three-dimensional global coronal magnetic field. The procedure for constructing the magnetic field model based on these magnetograms is described in Section~\ref{sec:solar wind background}. To further constrain the properties of the filament and the embedded MFR, we also employ photospheric vector magnetograms from SDO/HMI together with extreme ultraviolet (EUV) observations from SDO/AIA and EUVI on board STEREO. These multi-view observations provide constraints on the filament morphology, footpoint locations, and eruption geometry, which are used to determine the parameters of the MFR as discussed in Section~\ref{sec:filament}.

\section{Numerical Setup} 
\label{sec:MHD}
\subsection{Solar Wind Background Relaxation}
\label{sec:solar wind background}
To obtain a steady-state solar wind background constrained by the observational magnetogram, we employ the open-source MPI-AMRVAC 3.1 code to conduct an ideal MHD simulation in spherical geometry, incorporating an internal energy equation with a reduced polytropic index $\gamma=1.05$. The dimensionless and conservative forms of the ideal MHD equations are as follows:
\begin{gather}
    \label{mhd_rho}
    \frac{\partial \rho}{\partial t}+\nabla \cdot(\rho\mathbf{v})=0,\\
    \label{mhd_v}
    \frac{\partial (\rho\mathbf{v})}{\partial t}+\nabla\cdot(\rho\mathbf{vv}-\mathbf{BB}+\frac{\mathbf{B}^2}{2}\mathcal{I}+p\mathcal{I})=\rho\mathbf{g},\\
    \label{mhd_e}
    \frac{\partial e_{\mathrm{int}}}{\partial t}+\nabla\cdot(\mathbf{v}e_{\mathrm{int}})=-p\nabla\cdot\mathbf{v},\\
    \label{mhd_vB}
    \frac{\partial\mathbf{B}}{\partial t}+\nabla\cdot(\mathbf{vB}-\mathbf{Bv})=0,\\
    \label{mhd_B}
    \nabla\cdot\mathbf{B}=0,
\end{gather}
where $\mathbf{v}$ is the velocity, $\mathbf{B}$ is the magnetic field, $\rho$ is the density, $p$ is the thermal pressure, $\mathbf{g}=-g\mathbf{e}_r$ is the gravity acceleration, $e_{\mathrm{int}}=p/(\gamma-1)$ is the internal energy per unit volume, and $\mathbf{J}=\nabla\times\mathbf{B}$ is the electric current density. Following our previous work \citep{Li2026Global}, we adopt $\gamma=1.05$ as a simplified treatment to model the solar wind effects. The simulation domain is $\displaystyle [r_{\mathrm{min}},r_{\mathrm{max}}]\times[\theta_{\mathrm{min}},\theta_{\mathrm{max}}]\times[\phi_{\mathrm{min}},\phi_{\mathrm{max}}]=[1.001R_\odot,3.500R_\odot]\times[0\degree,180\degree]\times[0\degree, 360\degree]$. The simulation domain is resolved by $500\times180\times360$ cells. The grids along $r$-, $\theta$-, and $\phi$-directions are uniform. 

The initial conditions of the global solar wind model are described below. The initial magnetic field configuration is the Outflow field model proposed by \citet{rice2021global} with a Parker solar wind profile, where $v_1=40~\mathrm{km/s}$ on the top boundary and the spherical harmonics $l_{max}=10$, calculated by MagWind \citep{magwind2025}, which is archived on Zenodo at \url{https://doi.org/10.5281/zenodo.17700514}. The bottom input of the Outflow field is the synchronic frame observed by SDO/HMI on 2023 May 2. At the time of the eruption on 2023 April 29, the source region was positioned close to the east limb, resulting in significant projection effects in the magnetogram data. Consequently, we adopt the synchronic frame acquired three days later. Given that this filament eruption took place in a quiet-Sun region, the magnetic field evolution over this short period is expected to be minimal. The synchronic maps have a resolution of 3600 points in Carrington longitude and 1440 points equally spaced in sine latitude. The synchronic frame updates the first 120° of longitude in the original synoptic map with full-disk magnetic field data from the corresponding observation date. This ensures that this section of the map accurately reflects the up-to-time magnetic field characteristics. 

The initial atmosphere is an isothermal one constructed from the conservation of density flux $\rho v_r r^2=const.$, where the radial velocity $v_r$ is obtained with a 1D Parker solar wind (PKSW) profile \citep{Parker1958solarwind, leer1991solarwind} solved with the Lambert functions \citep{Cranmer2004lambertPKSW}. The density on the bottom boundary $\rho_b$ is $4.682\times 10^{-16}~\mathrm{g\cdot cm^{-3}}$. The initial density is therefore stratified along the radial direction, in accordance with the outflow field configuration.

A set of self-consistent, physics-based boundary conditions is employed for the background MHD simulations, which is similar to \citet{Li2026Global}. For the bottom boundary, the magnetic field is fixed to the Outflow field components on the ghost layer close to the physical domain, and is extrapolated on the outer ghost layer. The density, radial velocity, and temperature are fixed to the PKSW, while the horizontal components of the velocity are set to zero. For the outer boundary, a zero-gradient extrapolation is employed for the density and thermal pressure. A no-inflow radial momentum boundary is adopted here to maintain the accuracy and stability of the relaxation. To ensure the divergence-free condition $\nabla\cdot \mathbf{B}=0$, the quantity $r^2 B_r$ is zero-gradient extrapolated. The tangential velocity and magnetic field components are constrained to zero, commonly termed as half-slip boundary conditions \citep{Lynch2021CME,wyper2021model}. At both poles, we fill ghost cells by reflecting across the pole and shifting longitude by $\pi$, using symmetric conditions for scalars and radial components and antisymmetric conditions for tangential components \citep{vanrony2007hybridAMR}.

\begin{figure*}
    \centering
    \includegraphics[width=\textwidth]{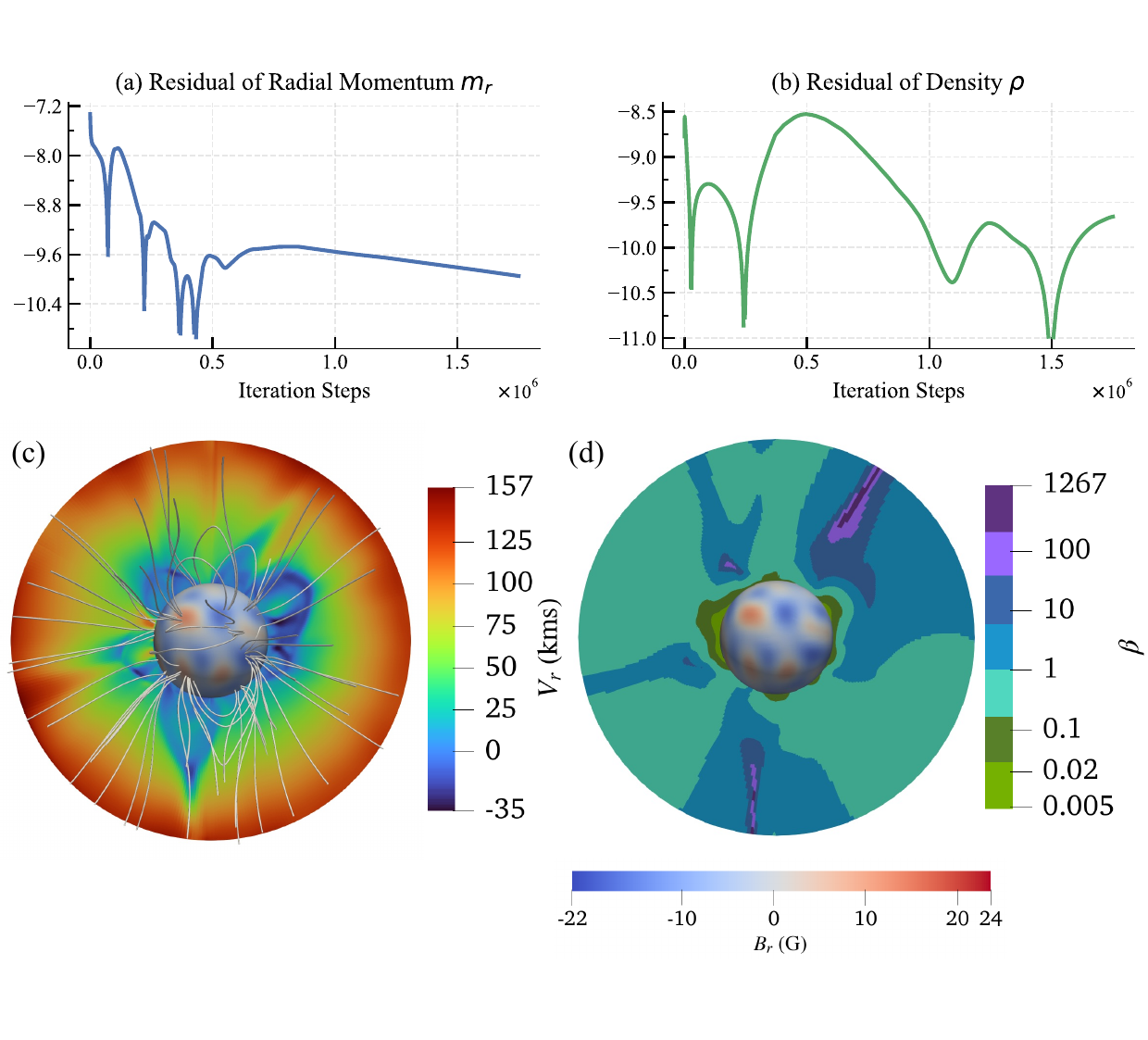}
    \caption{MHD relaxation process for the initial condition of magnetic field and thermodynamic variables. (a) Evolution of the residual of the radial momentum $m_r$ through the whole relaxation process with the horizontal axis representing the iteration steps. (b) Evolution of the residual of the density $\rho$. (c) Relaxed global magnetic field, overlaid with the distribution of the radial velocity $V_r$ in the plane perpendicular to the line of sight. (d) Distribution of the plasma beta $\beta$ on the same plane. }
    \label{fig:initial01}
\end{figure*}

The relaxed solar wind background is displayed in Figure~\ref{fig:initial01}. Based on the initial and boundary conditions, steady distributions of thermodynamic variables are established. We evaluate the steady condition with the similar approach in \citet{perri2023coconut2} and calculate residuals of the radial momentum and density. In Figures~\ref{fig:initial01}(a) and (b), it can be seen that the momentum residual becomes relatively stable after $\sim 10^6$ iterations and remains $10^{-9.6}$, while the density residual also maintains a low level. This indicates the steady state of the overall solar wind background. Thermodynamic quantities, including velocity, density, and thermal pressure, are well coupled with the solar wind flow field. The magnetic field is also affected by the solar wind flow, becoming stretched and reshaped. The global magnetic field is displayed in Figure~\ref{fig:initial01}(c), while the slice perpendicular to the line of sight displays the radial velocity distribution. There are corresponding low-velocity regions around low-altitude coronal loops. Meanwhile, a larger fraction of previously closed magnetic field lines open up, while some magnetic loop systems evolve into streamers and pseudo-streamers characterized by cusp features. The plasma beta $\displaystyle \beta = \frac{2 p}{B^{2}}$ after the MHD relaxation is shown in Figure~\ref{fig:initial01}(d). It can be seen that the low-velocity regions shown in Figure~\ref{fig:initial01}(c), corresponding to the loop, streamer, and pseudo-streamer regions, are associated with relatively large $\beta$ values on the order of $\sim 10^{2}$ \citep{Gary2001SoPhbeta, Peter2015A&AFFField_beta}. The maximum $\beta$ locates above the cusps along the HCS structure, where it reaches values on the order of $\sim 10^{3}$ \citep{Vasquez2011SoPhWHI_beta_obs}. In other regions, the plasma $\beta$ lies between 0.1 and 10, while the minimal value is $\sim 10^{-3}$. This range of $\beta$ values is acceptable for coronal plasma in numerical simulations and is consistent with realistic physical conditions \citep{Gary2001SoPhbeta}. It also reflects the effect of the solar wind in stretching and dragging the magnetic field structures together with the plasma flow.

\subsection{Filament Embedding}
\label{sec:filament}
After obtaining the solar-wind-relaxed steady coronal background, we embed an MFR at the location of the observed erupting filament to construct the pre-eruptive filament system. In observations, the spine and footpoints of the eruptive filament are clearly identifiable and it is located in a quiet-Sun region. Moreover, the full eruption process observed by SDO and STEREO suggests that the magnetic structures supporting this filament is likely an MFR. Therefore, we use the RBSL method \citep{titov2018rbsl} in spherical coordinates \citep{guo2019rbsl,guo2021rbslsphere} to embed an MFR in the global corona model in accordance with the observed filament. It is noted that the filament footpoints lie in a quiet-Sun region where the magnetic field strength is relatively weak, approximately $\sim 10\text{--}20~\mathrm{G}$. Under such conditions, it is difficult to self-consistently form a sufficiently sheared magnetic configuration through magnetic-field extrapolation or magneto-frictional relaxation methods. Moreover, the objective of this work is to investigate the eruption and dynamic evolution of the filament rather than its formation or triggering. Using the RBSL method allows us to construct a flux-rope configuration consistent with the observations while reducing the complexity of the initial modeling setup \citep{guo2019rbsl, li2025rbsl, titov2018rbsl}.
 
\begin{figure*}
    \centering
    \includegraphics[width=\textwidth,height=0.76\textheight,keepaspectratio]{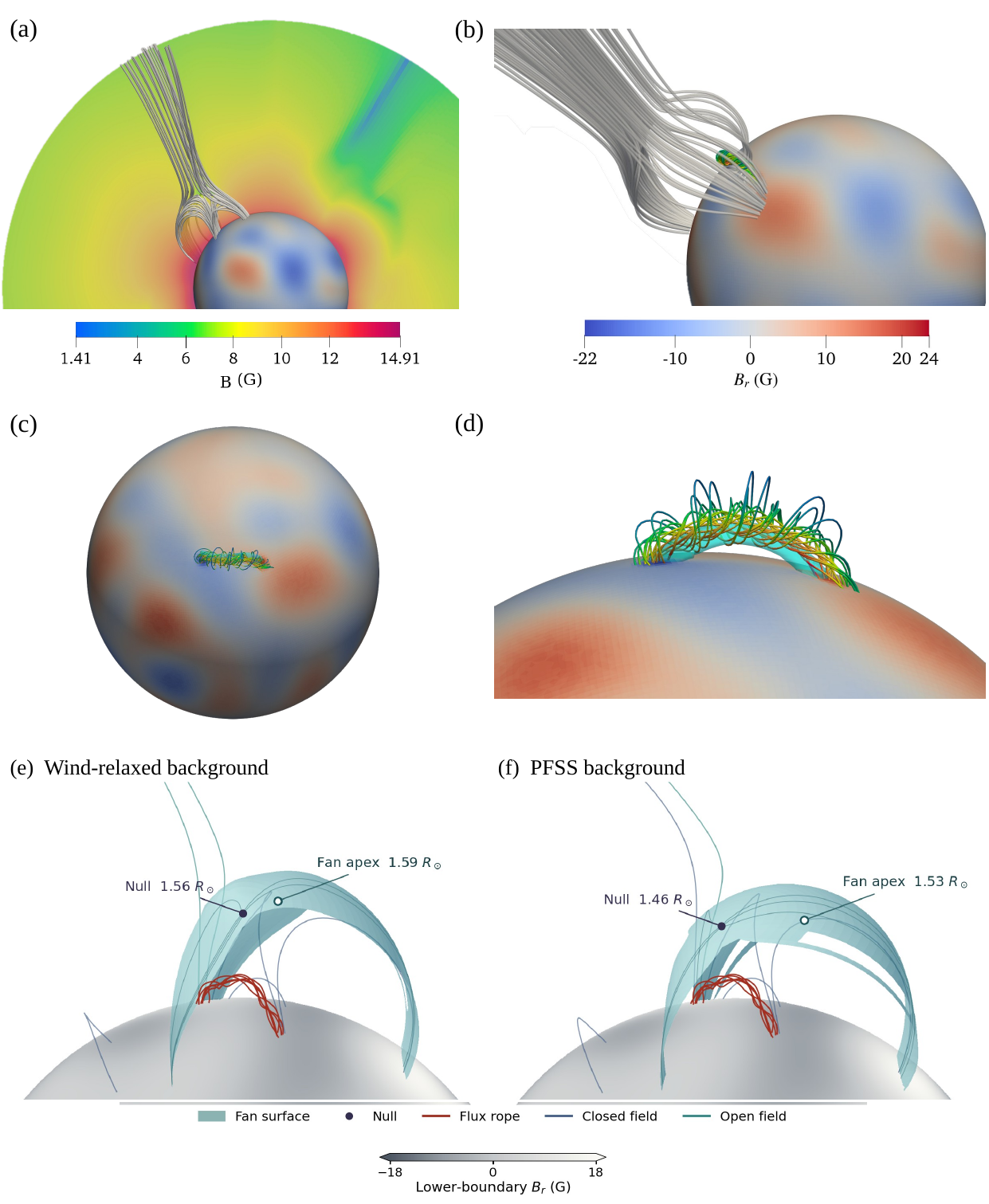}
    \caption{Pre-eruptive magnetic field configurations in the region of interest and the embedded RBSL MFR. (a) Background magnetic field configuration of the pseudo-streamer, overlaid with the magnitude of the magnetic field $\mathbf{B}$ distribution on the perpendicular slice. (b) Complete initial condition with the pseudo streamer and RBSL MFR. (c) Embedded RBSL and the inserted filament material visualized with the contour of density overlaid in cyan. (d) Side view of the embedded RBSL and filament. (e, f) Side views of the MFR and the fan separatrix traced from the upper magnetic null in the solar-wind-relaxed and PFSS backgrounds, respectively. Filled and open circles mark the null and the point of maximum heliocentric radius on the traced fan. Grayscale shading shows the radial magnetic field at the lower boundary.}
    \label{fig:initial02}
\end{figure*}

There are four parameters controlling the properties of the MFR, including the three-dimensional path of the MFR ($\mathcal{C}$), the minor radius ($a$), the toroidal flux ($F$), and the electric current ($I$). The parameters are derived from observations. In the following, we describe in detail how these four parameters are determined. We measure the path and footpoints of the filament in STEREO/EUVI $195$ \AA~observations in Figures~\ref{fig:observations}(d), (e), and (f) and project them onto the field of view of HMI and AIA. Because the filament was located close to the eastern limb in the SDO view when it erupted on 2023 April 29, the photospheric magnetic field at the filament location could not be accurately determined. To better constrain the magnetic configuration, we therefore use the magnetic field observed three days later on 2023 May 2, when solar rotation had brought the filament footpoint region closer to the disk center. Since the filament is a quiescent filament and the magnetic field in its footpoint region remained relatively weak and stable during this period, this approach provides a reasonable estimate of the underlying magnetic distribution. Based on this magnetogram, we determine the projected positions of the footpoints and its main axis within the SDO field of view, as well as the magnetic flux of the footpoints. The minor radius $a$ of the embedded MFR is measured as $a = 40\,\mathrm{Mm}$. We then adjust the three-dimensional path $\mathcal{C}$ and project it in spherical coordinates back to the SDO view to compare with the observations, which is displayed in Figure~\ref{fig:initial02}(b). By setting the height of the highest point of the MFR axis to $70~\mathrm{Mm}$, we obtain the geometry of the MFR that most closely resembles the observed filament structure. The path and footpoint positions are shown in Figure~\ref{fig:initial02}(c). Figures~\ref{fig:initial02}(a) and (b) show the background magnetic field of the filament, with the MFR embedded in a pseudo-streamer configuration.
 
The footpoint magnetic flux was estimated from the photospheric vector magnetic field measured by SDO/HMI, giving a reference flux $F_0 = 5.431 \times 10^{19}\,\mathrm{Mx}$. For the electric current $I$ of the MFR, we first determine the equilibrium current $I_{\rm eq}$ based on the relation 
$F = \pm \frac{3}{5\sqrt{2}} \mu I a$ from \citet{titov2018rbsl}, which satisfies the internal equilibrium condition of the RBSL flux rope, and where the sign is determined by the MFR helicity. In practice, the magnetic flux $F$ of eruptive MFRs is commonly larger than the photospheric flux estimated from HMI magnetograms \citep{guo2019rbsl,guo2021rbslsphere}. We therefore perform a set of parameter tests by scaling the footpoint flux as $F = nF_0$ with $n=4,~6,~8,~10$. Among these cases, $8F_0$ provides the configuration that best matches the observed filament morphology while maintaining a moderate twist index, as shown in Figures~\ref{fig:initial02}(b), (c) and (d). To investigate the eruptive evolution of the MFR rather than its triggering, with the axial flux fixed at \(F=8F_0\), currents from \(1.1I_{\rm eq}(8F_0)\) to \(1.3I_{\rm eq}(8F_0)\) are tested. The run with \(I=1.3I_{\rm eq}(8F_0)\) best reproduced the observed eruption kinematics. Its immediate rise is consistent with an initial outward Lorentz force imbalance. In addition, the sign of the MFR helicity, which determines the direction of the electric current in the RBSL model, is constrained from observations. The untwisting motion of the erupting filament observed by SDO/AIA, together with the relative positions of the filament footpoints and the polarity inversion line (PIL) \citep{chen2014imaging, ouyang2015flux}, indicates that the helicity of the MFR is positive.

After embedding the MFR into the relaxed solar wind background, we further insert filament material consistent with the observations, as outlined by the cyan contour in Figures~\ref{fig:initial02}(c) and (d). This treatment is introduced to reproduce the thermodynamic signature of the observed filament, which is characterized by cool and dense plasma embedded in the coronal magnetic structure \citep{chen2011LRSPfilament}. Since the formation of the filament and the associated plasma condensation process are beyond the scope of this study, we prescribe the filament material directly. Specifically, dense plasma is placed in the lower part of the embedded MFR, where filament material is expected to be magnetically supported. Guided by previous theoretical and numerical estimates \citep{guo2022filament}, we prescribe the filament region to occupy approximately the lower $1/3$--$1/2$ of the MFR body for the present magnetic configuration. Within this region, the density is enhanced to approximately 30 times the local background value, following values commonly adopted in idealized prominence MHD simulations \citep{Zhou2018filament_oscill, guo2023MFRbirth-death}. The gas pressure is kept unchanged during this prescription, which preserves the pre-existing pressure distribution and maintains numerical stability. Consequently, the increased density also produces a substantially lower filament temperature, consistent with the cool and dense nature of filament plasma.

To further characterize the magnetic environment of the embedded MFR, Figures 3(e) and (f) compare the pseudo-streamer configurations in the solar-wind-relaxed background and the potential field source surface (PFSS) background adopted in Case (2), as described in Section 3.3. The magnetic null point and the apex of the fan surface are located at heliocentric distances of $1.56\,R_\odot$ and $1.59\,R_\odot$, respectively, in the solar-wind-relaxed background, compared with $1.46\,R_\odot$ and $1.53\,R_\odot$ in the PFSS background. The higher null point and the greater radial extent of the fan surface indicate a more extended pseudo-streamer configuration in the solar-wind-relaxed background.

\subsection{MHD Simulation}
\label{sec:MHD simulation}
For the MHD simulation of the filament eruption, we use the same MHD equations and boundary conditions as those in the solar wind relaxation model of Equations~(\ref{mhd_rho}), (\ref{mhd_v}), (\ref{mhd_e}), (\ref{mhd_vB}) and (\ref{mhd_B}). This latter allows the filament matter to cross the top boundary without notable reflections. 

To focus on the detailed dynamics of the filament eruption and improve the numerical efficiency, the adaptive mesh refinement (AMR) criteria is activated after the MFR is inserted and is applied within a selected region of interest containing the embedded MFR. The refinement and coarsening criteria are determined from the electric current density $\mathbf{J}$. Cells satisfying $|\mathbf{J}|\Delta/|\mathbf{B}|>0.1$ are refined up to the maximum AMR level of 4, where $\Delta$ denotes the minimum local grid spacing among the $r$, $\theta$, and $\phi$ directions. A multi-level refinement strategy with progressively relaxed thresholds at coarser levels is adopted to provide smooth transitions between refinement levels while maintaining overall numerical efficiency. This AMR strategy enables a finest resolution of $\Delta r = 6.25 \times 10^{-4}\,R_\odot \sim 435\,\mathrm{km}$ and $\Delta\theta = \Delta\phi = 0.125^\circ$.

For the numerical discretization, the Harten–Lax–van Leer (HLL) approximate Riemann solver is adopted to compute the numerical fluxes. Spatial reconstruction is performed using the van Leer limiter to maintain stability while preserving sharp gradients. The divergence of the magnetic field is controlled with the generalized Lagrange multiplier (GLM) approach \citep{dedner2002glm}. For time integration, we employ the third-order Strong Stability Preserving Runge–Kutta scheme (SSPRK3) \citep{Gottlieb1998TotalVD, rony2023mpi}, which satisfies the Total Variation Diminishing (TVD) condition and permits a Courant–Friedrichs–Lewy (CFL) number close to 0.8.

To assess the effects of the solar-wind shaped environment on the MFR eruption, we perform two additional control simulations. With Case (1) corresponding to the original simulation above, Case (2) adopts a PFSS background magnetic field constructed from the same magnetogram with a source surface at 3.5 \(R_\odot\) and a maximum spherical harmonic degree of 10. The initial atmosphere is isothermal and hydrostatic, with a temperature of 2 MK, a base hydrogen number density of \(10^8\) cm\(^{-3}\), and zero velocity. Case (3) adopts the same atmosphere but retains only the RBSL magnetic field. Both control simulations employ \(\gamma=5/3\) without explicit heating, thermal conduction, or radiative cooling. The RBSL parameters, filament insertion procedure, numerical resolution, and AMR settings remain unchanged. Case (3) serves solely as a numerical control for the intrinsic instability of the inserted RBSL flux rope in the absence of an external magnetic field. Only Cases (1) and (2) represent physical scenarios.

\section{Simulation Results}
\label{sec:results}
We perform a data-constrained MHD simulation of the observed filament eruption embedded in the solar-wind-relaxed coronal background. The simulation successfully reproduces the large-scale evolution of the erupting MFR and the associated filament material also behaves appropriately in the inner corona. The early evolution of the MFR is studied and filament material in the solar-wind-relaxed inner corona. The following subsections describe the initial rise and expansion, the filament kinematics and thermodynamic evolution, and the response of the surrounding magnetic topology within the simulation domain.

\subsection{Evolution of the Filament Eruption}
\label{sec:results:eruption}

\begin{figure*}[p]
    \centering
    \includegraphics[width=0.9\textwidth,height=0.85\textheight,keepaspectratio]{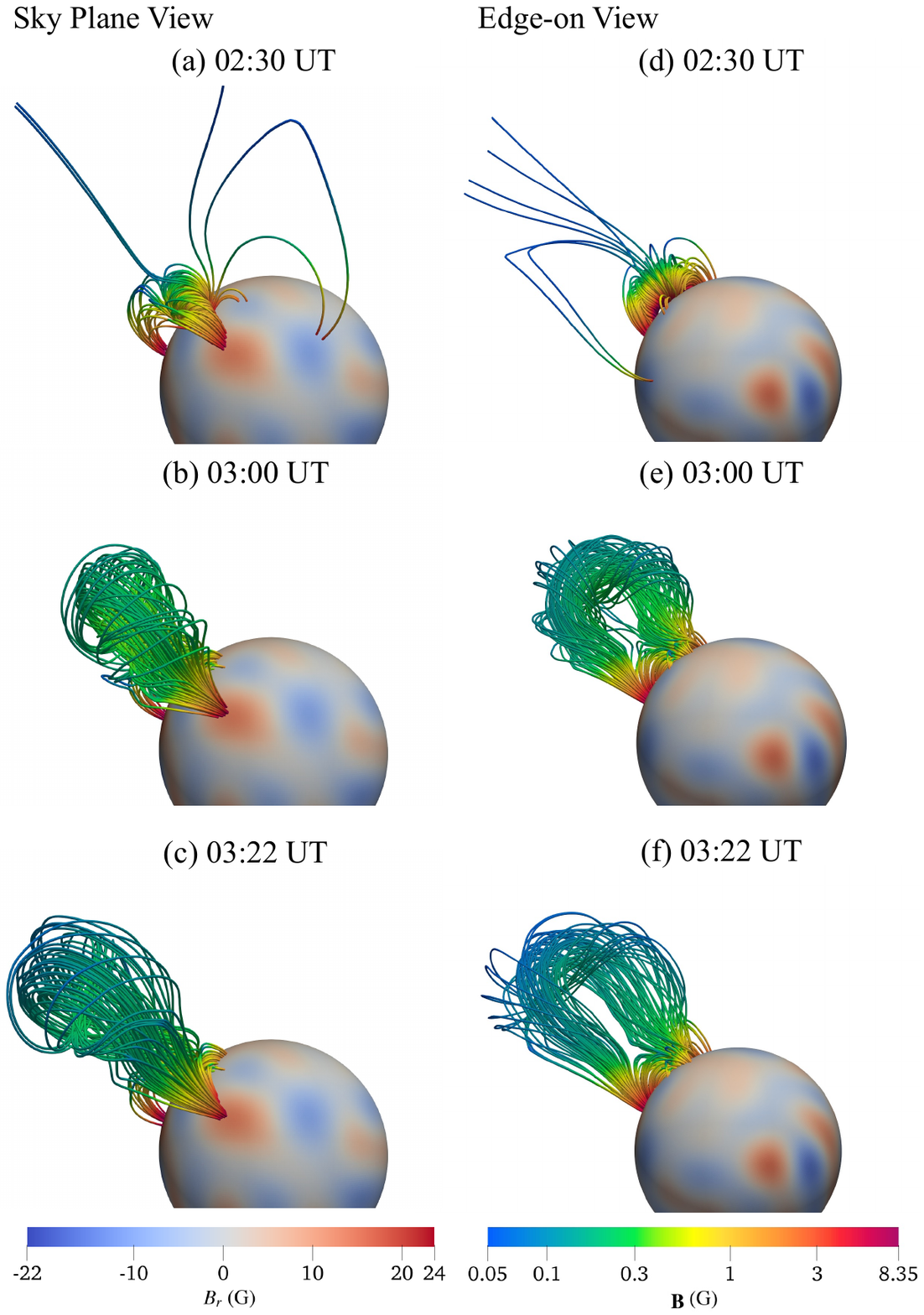}
    \caption{Three-dimensional magnetic field configuration of the MFR eruption. (a, b, c) View on the sky-plane (namely, the SDO perspective) at 02:30 UT, 03:00 UT, and 03:22 UT, respectively, with $B_r$ on $r=1.001R_\odot$ surface. (d, e, f) Side view. An animation showing the evolution from 02:30 to 03:42 UT is provided as the ancillary file \texttt{fig04anim.mp4}.  }
    \label{fig:04maglines}
\end{figure*}

Figure~\ref{fig:04maglines} shows the three-dimensional evolution of the eruptive magnetic structure from two viewing angles of the MHD simulation. After the MFR is embedded into the relaxed solar wind background, the system evolves self-consistently and the magnetic flux rope begins to rise. Figures~\ref{fig:04maglines}(a), (b), and (c) display the eruption process of the embedded MFR with the viewpoint locating at the SDO position at 02:30 UT, 03:00 UT, and 03:22 UT, respectively. Figures~\ref{fig:04maglines}(d), (e), and (f) show the evolution from the edge-on view, from where the morphology of the MFR is clearer. 

At 02:30 UT in Figures~\ref{fig:04maglines}(a) and (d), the MFR is still relatively compact with high twist and rooted in a localized source region. By 03:00 UT in Figures~\ref{fig:04maglines}(b) and (e), the MFR has risen and expanded substantially, forming a bundle of highly curved field lines that arch away from the surface. Certain post-reconnection loops have already formed. At 03:22 UT in Figures~\ref{fig:04maglines}(c) and (f), the expansion becomes even more pronounced, with the field lines reaching larger heights, close to the top boundary of the simulation domain. It can be seen that the propagation direction of the erupting MFR is slightly shifted to the south, but the direction remains largely radial at this stage, consistent with observations. The twisted MFR structure exhibits evident untwisting and expansion. Meanwhile, additional post-flare loops are formed below. In the sky-plane view in Figures~\ref{fig:04maglines}(a), (b), and (c), the main axis of the erupting MFR is generally consistent with the observed morphology of the erupting filament material.

\begin{figure*}[p]
    \centering
    \includegraphics[width=\textwidth]{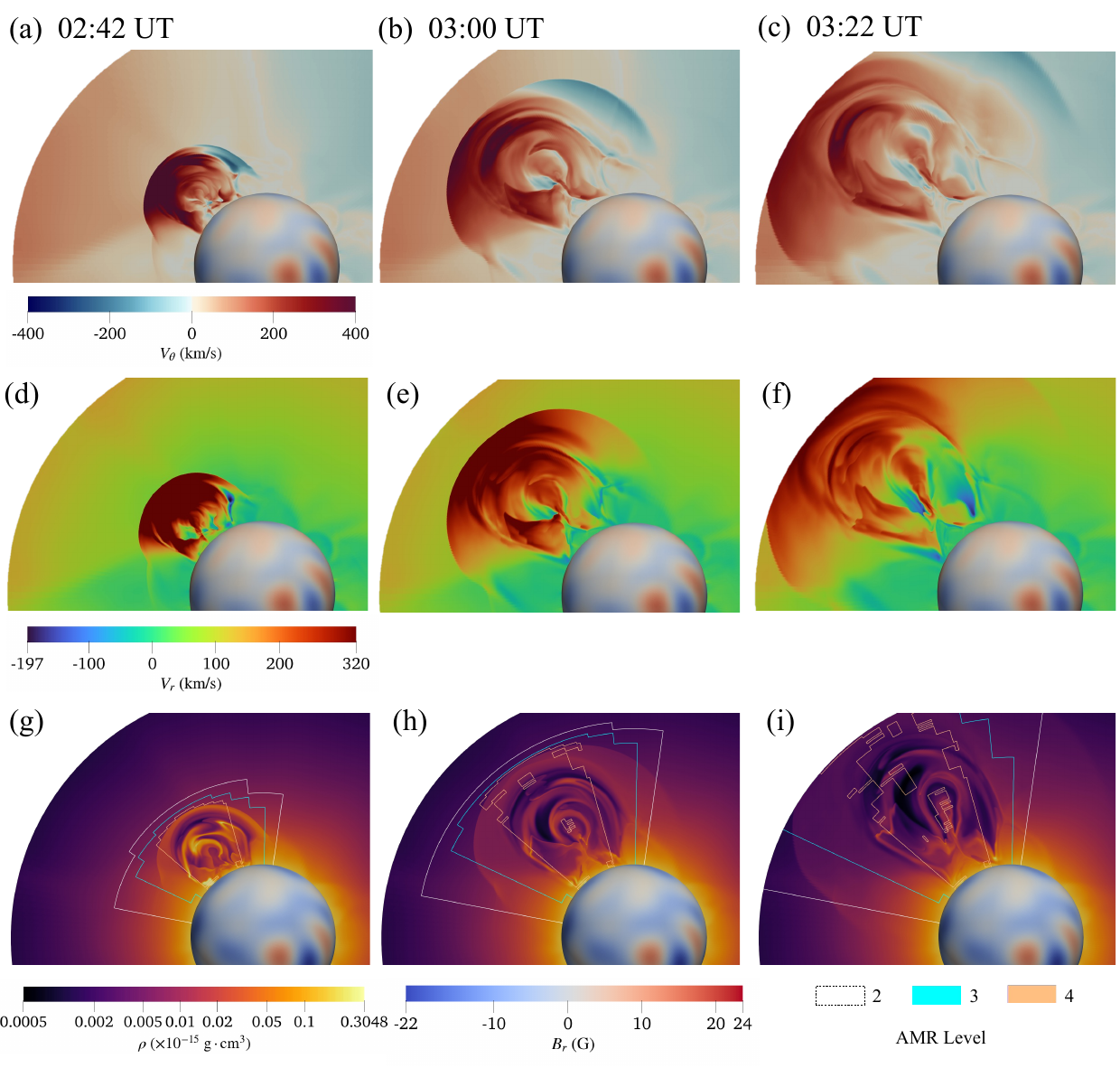}
    \caption{Edge-on slices showing the evolution of the latitudinal velocity $V_\theta$, radial velocity $V_r$, and density $\rho$ during the eruption. The columns correspond to 02:42 UT, 03:00 UT, and 03:22 UT, respectively. Panels (a--c), (d--f), and (g--i) show $V_\theta$, $V_r$, and $\rho$, respectively. The lower boundary is colored by the radial magnetic field $B_r$. In panels (g--i), white, cyan, and light-orange lines mark interfaces between AMR refinement levels, colored according to the higher level of the two adjacent regions: levels 2, 3, and 4, respectively. The corresponding colorbars and AMR legend are shown below the panels.}
    \label{fig:05variables}
\end{figure*}

The evolution of the filament plasma is examined through the density and velocity distributions in the simulation, which are shown in Figures~\ref{fig:05variables}. We present the evolution of the latitudinal velocity $V_\theta$, the radial velocity $V_r$, and the density $\rho$ during the eruption process in the MHD simulation at the edge-on viewpoint. In Figures~\ref{fig:05variables}(a), (b), and (c), $V_\theta$ distributions at 02:42 UT, 03:00 UT, and 03:22 UT are presented. It shows that the eruption is accompanied by certain latitudinal deflection and transverse motion on the right side of the MFR and its background magnetic field, with the expanding structure developing increasingly evident angular flow patterns as it propagates outward. This velocity pattern may be associated with the asymmetric magnetic configuration surrounding the MFR, particularly the location of the pseudo-streamer null point on one side of the embedded MFR, as shown in Figure~\ref{fig:initial02}(e).The evolution of $V_r$ shown in Figures~\ref{fig:05variables}(d), (e), and (f) illustrates the outward propagation of the erupting structure, with enhanced radial flows outlining the leading front and complex velocity patterns within the MFR. At the later stage of the evolution, a portion of the plasma beneath the flux rope exhibits fallback motion, as indicated by the negative radial velocity. The overall density evolution with AMR mesh boundaries overlapping in Figures~\ref{fig:05variables}(g), (h), and (i) exhibits the characteristic three-part structure of a CME \citep{chen2011review}, including a bright leading front corresponding to the shock driven by the erupting MFR, a dark cavity marking the location of the MFR, and a bright core enclosed within the flux rope, which represents the filament material inserted and evolved in the simulation. Due to the fine AMR strategy, complex density structures develop in the erupting flux-rope region, visible in Figures~\ref{fig:05variables}(h) and (i), accompanied by transverse motions at the corresponding locations in Figures~\ref{fig:05variables}(b) and (c) and fallback of plasma at lower heights in Figures~\ref{fig:05variables}(e) and (f). 

The energy evolution further illustrates the dynamics of the eruption. The initial free magnetic energy is \(5.43\times10^{31}\) erg, and it decreases to \(1.26\times10^{31}\) erg within the computational domain over 71.7 mins. The kinetic energy increases from \(5.11\times10^{30}\) erg to \(1.11\times10^{31}\) erg within the first approximately 2 min and subsequently decreases gradually. The initial increase in kinetic energy coincides with the rapid decrease in magnetic energy, consistent with the rapid acceleration of the MFR driven by the initial Lorentz force imbalance.

Overall, the magnetic and plasma evolution in the simulation is mutually consistent and outlines a dynamically complex eruption process, involving MFR expansion, variations of the magnetic structure driven by magnetic reconnections, radial and non-radial motion, and large-scale plasma transport. 

\subsection{Early Eruption Kinematics and the Role of the Coronal Background}
\label{sec:results:kinematics}

\begin{figure*}
    \centering
    \includegraphics[width=\textwidth]{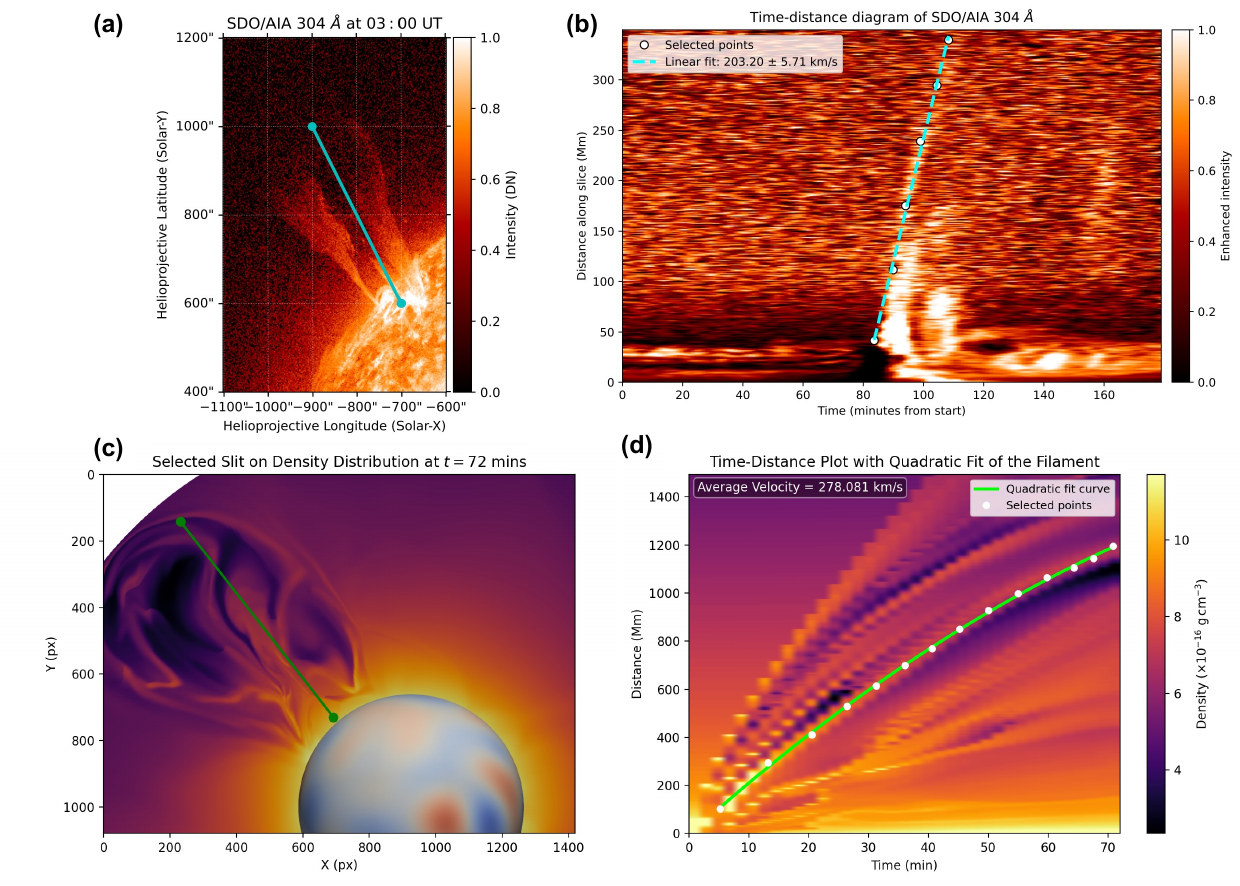}
    \caption{Time--distance diagram of observations from SDO/AIA and MHD simulations. (a) A submap from SDO/AIA 304 \AA~focusing on the eruption region at 03:00 UT. The cyan line connecting its two endpoints indicates the location of the slit used for the time–distance analysis. The horizontal and vertical axes represent the helioprojective longitude and latitude, respectively. (b) Time--distance plot calculated from observations. The white points denote the manually selected positions of the filament leading edge. The cyan curve represents a linear fit to these points, indicating an early-stage rise velocity of $203.20 \pm 5.71~\mathrm{km/s}$. The horizontal axis shows time (minutes), and the vertical axis shows distance (Mm). The colorbar represents the normalized enhanced intensity. (c) Mass density, $\rho$ on the plane of sky. The green line indicates a predefined slit. (d) Time--distance diagram of MHD simulations. The horizontal axis shows time and the vertical axis shows distance along the slit. Colors of $\rho$ are labeled by the colorbar. The white points mark the leading edge of the filament along its propagation path. The green curve is a quadratic fit. The displacement of the filament-material leading edge between the first and last tracked positions gives a mean speed of 278~km~s$^{-1}$.}
    \label{fig:06time_distance}
\end{figure*}

We examine the kinematics of the MFR eruption by conducting time-distance analysis of MHD simulations and observations. The lifting velocity of the eruptive filament is estimated through time–distance analysis in the slice of density $\rho$ distribution in Figure~\ref{fig:06time_distance}. 

\begin{figure*}
    \centering
    \includegraphics[width=\textwidth]{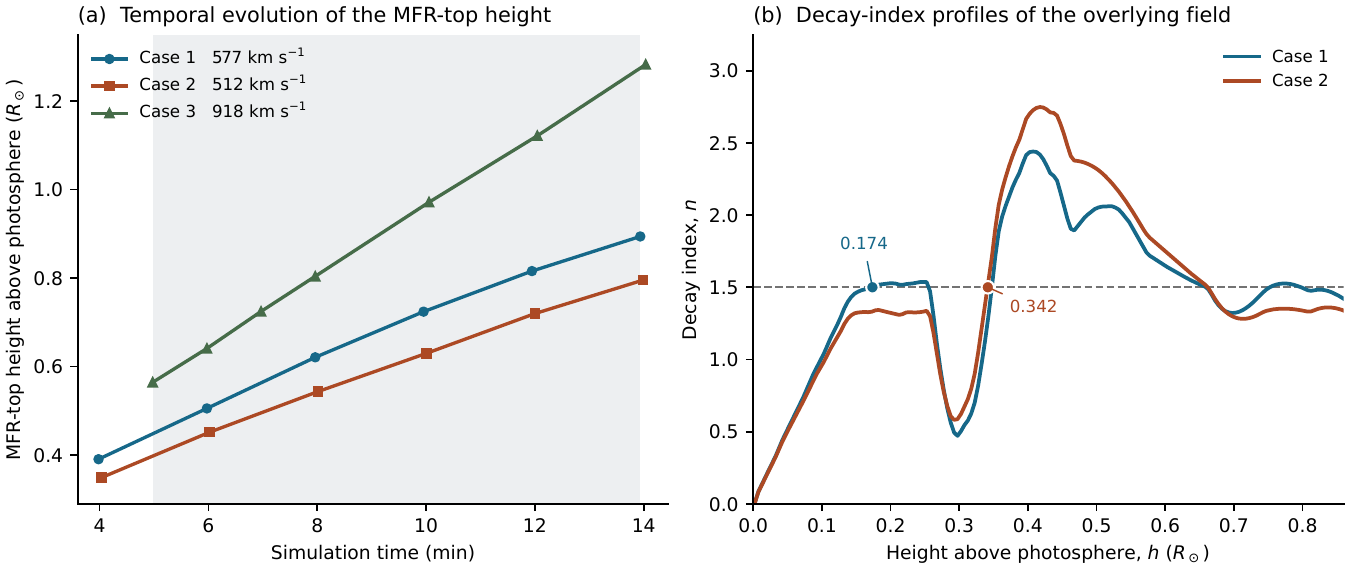}
    \caption{Effects of different coronal backgrounds on the MFR eruption. (a) Height–time profiles of the MFR apex in Cases~1--3. The shaded region indicates the time interval used to calculate the mean rise velocities. (b) Decay-index profiles of the pre-eruptive horizontal magnetic field along the eruption path in Cases~1 and~2. The dashed line indicates $n=1.5$, and the dots mark the first crossings of this reference value.}
    \label{fig:background_comparison}
\end{figure*}

To analyze the kinematics, we select the final snapshot at $t=72~\mathrm{mins}$ of the MHD simulation and make a slit along the eruptive direction of the embedded MFR and filament material, which is radial, similar to observations, as shown in Figure~\ref{fig:06time_distance}(c). We first identify the leading edge of the erupting filament material along the slit, corresponding to the relatively dense plasma located between the bright front and the trailing material on the post-eruption loop. These positions are marked by the white points in Figure~\ref{fig:06time_distance}(d). A quadratic fit is then applied to these points to obtain the time--distance curve, shown by the green line. Shortly after the start of the simulation, the MFR erupts immediately due to the imposed non-equilibrium current, resulting in a slightly higher velocity during the early phase. At later times, as the eruption approaches the top boundary of the simulation domain, the speed gradually decreases. The velocity derived from the quadratic fit decreases from approximately 360 to 190 km s\(^{-1}\) over the tracked interval, corresponding to a fitted acceleration of approximately \(-43\) m s\(^{-2}\). The mean velocity between the first and last tracked positions is 278 km s\(^{-1}\). 

To further compare with the observations, we also analyze the kinematics of the filament eruption in the SDO/AIA 304 Å channel. The analysis is performed over the time interval from 01:00 UT to 03:59 UT, throughout the entire process of the eruption. A certain slit perpendicular to the main axis of the eruptive filament is chosen in Figure~\ref{fig:06time_distance}(a), which is represented in the cyan color. Due to the limited field of view of SDO, the slit is selected only up to a height of $\sim 300~\mathrm{Mm}$ above the solar surface rather than extending farther outward. Within this range, SDO/AIA captures a relatively clear and complete view of the filament morphology. The time--distance diagram calculated along this slit, shown in Figure~\ref{fig:06time_distance}(b), indicates an early-stage rising velocity of $203.20 \pm 5.71~\mathrm{km/s}$. During the later phase of the eruption, the filament remains approximately at a constant velocity in the observations. The observed velocity is smaller than that obtained from the MHD simulation. This discrepancy may partly arise from simplifications in the modeled overlying magnetic field and the prescribed initial MFR configuration, both of which affect the eruption kinematics. Nevertheless, the simulated filament reproduces the overall outward motion and the main morphological features of the observed eruption.

Figure~\ref{fig:background_comparison}(a) compares the MFR heights in the three cases introduced in Section~\ref{sec:MHD simulation}. At each snapshot, the apex height is determined from the highest point of the magnetic field lines traced from similar footpoints. Over the early interval of approximately 5--14~min, the mean velocities are 577, 512, and 918~km~s$^{-1}$ for Cases~1--3, respectively. Note that these values characterize the early rise of the MFR, while the 278~km~s$^{-1}$ value in Figure~\ref{fig:06time_distance}(d) characterizes the filament-material leading edge over a longer interval. Cases~1 and~2 exhibit similar kinematic evolution with evident deceleration, while Case~3 exhibits a substantially faster rise with an approximately constant propagation speed. The MFR rises approximately 13\% faster in Case~1 than in Case~2, and 79\% faster in Case~3 than in Case~2. The latter comparison shows how adding the PFSS field limits the rise of the same rope in the prescribed hydrostatic atmosphere.

The relatively small difference in the eruption kinematics between Cases~1 and~2 is consistent with the secondary role expected for solar wind drag in the inner corona \citep{Sachdeva2015,Sachdeva2017}. Nevertheless, the ambient outflow can reduce the aerodynamic braking of the rising MFR by decreasing its relative velocity with respect to the surrounding plasma. The differences between these two cases also reflect variations in the background magnetic configuration, coronal stratification, and thermodynamic treatment.

To further characterize the differences in the pre-eruptive magnetic environment shown in Figures~\ref{fig:initial02}(e) and (f), we compare the decay-index profiles of Cases~1 and~2 in Figure~\ref{fig:background_comparison}(b). The decay index is calculated as $n=-\mathrm{d}\ln B_h/\mathrm{d}\ln h$ along the eruption path \citep{Torok2005ApJkinkMFR,Kliem2006}, where $B_h$ is the magnitude of the horizontal background magnetic field and $h=r-R_\odot$ is the height above the photosphere. The profiles first reach the commonly adopted reference value of $n=1.5$ \citep{Kliem2006} at heights of $0.174\,R_\odot$ and $0.342\,R_\odot$ in Cases~1 and~2, respectively. In Case~1, $n$ subsequently falls below 1.5 before increasing again. Such non-monotonic decay-index profiles are often associated with complex overlying magnetic configurations \citep{Luo2022}. Since the height dependence of the overlying magnetic field can affect the kinematic evolution of erupting MFRs \citep{Torok2007}, these profiles, together with the differences in the pseudo-streamer topology, illustrate the potential indirect influence of the solar wind on the eruption through its modification of the ambient magnetic configuration.

\subsection{Magnetic Reconnection Signatures and Magnetic Topology}
\label{sec:results:topology}
\begin{figure*}
    \centering
    \includegraphics[width=\textwidth]{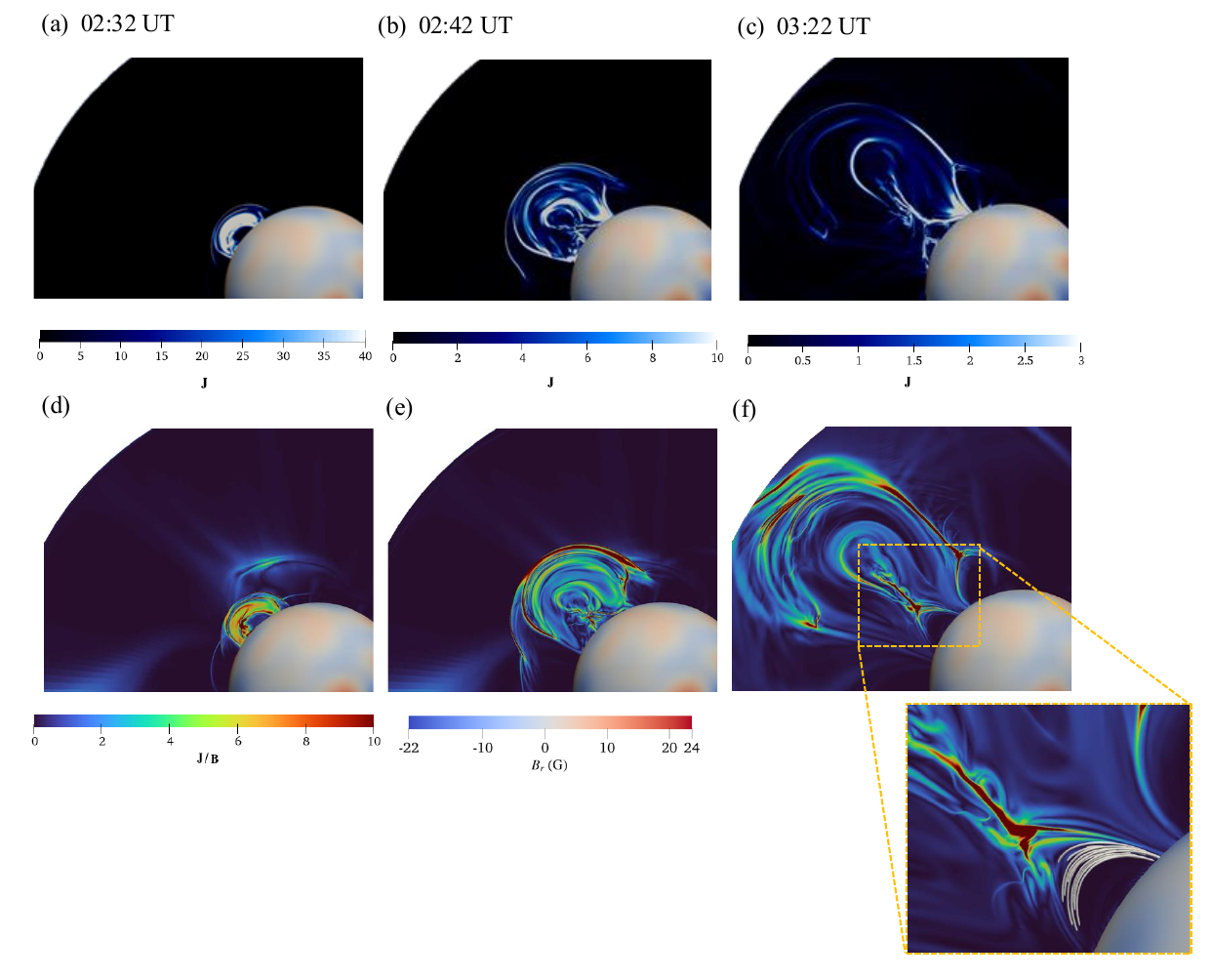}
    \caption{Edge-on slices of the current density $|\mathbf{J}|$ and $|\mathbf{J}|/|\mathbf{B}|$. (a, b, c) Current density $|\mathbf{J}|$ distributions at 02:32 UT, 02:42 UT, and 03:22 UT during the eruption. (d, e, f) Corresponding distributions of $|\mathbf{J}|/|\mathbf{B}|$. The lower boundary in all panels is colored by the radial magnetic field $B_r$. The yellow dashed box in panel (f) marks the zoom-in region in the lower right inset, where selected magnetic field lines are overplotted in white to show the detailed current sheet features around the loops.}
    \label{fig:07joverb}
\end{figure*}

To investigate the magnetic field evolution and magnetic reconnection during the eruption, we first analyze the evolution of the current density $|\mathbf{J}|$ and the ratio $|\mathbf{J}/\mathbf{B}|$, which serve as useful diagnostics of current-sheet formation and reconnection sites in the simulated coronal field in Figure~\ref{fig:07joverb}. Their spatial distributions reveal where strong electric currents accumulate as the MFR rises and interacts with the surrounding magnetic field. 

The current density distributions during the MFR eruption are shown in Figures~\ref{fig:07joverb}(a), (b), and (c), with the viewpoint located at an edge-on direction facing the MFR. At 02:32 UT in Figure~\ref{fig:07joverb}(a) and (d), the embedded RBSL MFR shows a strong current concentration when the eruption is still at an early stage. It indicates that the MFR exhibits a substantial Lorentz force, allowing it to overcome the confinement imposed by the surrounding background field and initiate its eruption. Subsequently, at 02:42 UT and 03:22 UT in Figures~\ref{fig:07joverb}(b), (e), (c), and (f), the MFR rises together with a high-current-density shock front and has complicated fine structures beneath it, including a toroidal current concentrated around the MFR axis, the elongated and finely structured current sheet stretched beneath the erupting MFR, and the enhanced currents distributed along the post-reconnection flare loops. Both the large-scale shock front and fine features of the current sheet are obtained due to the appropriate AMR strategy. At 03:22 UT in Figures~\ref{fig:07joverb}(c) and (f), the shock front has already expanded beyond the upper boundary of the computational domain where $r=3.5~R_\odot$, while the main axis has risen to about $r=2.2~R_\odot$. The right flank of the erupting MFR possibly reconnects with a magnetic null point above a lower coronal loop within the initial pseudo-streamer configuration shown in Figure~\ref{fig:initial02}, stretching and lifting the loop in the process \citep{Pellegrin2023PStreamer}. Moreover, in the zoom-in region of Figure~\ref{fig:07joverb}(f), detailed features of the current sheet above the flare loops are displayed. Meanwhile, the expansion of the MFR compresses the surrounding separatrix structures, producing a long, thin current sheet along the flux-rope envelope that extends toward the null point. This indicates that the reconnection at this stage involves not only the vertical current sheet below the MFR but also the external separatrix system of the pseudo-streamer \citep{wyper2021model,wyper2024model}.

\begin{figure*}[p]
    \centering
    \includegraphics[width=0.9\textwidth,height=0.84\textheight,keepaspectratio]{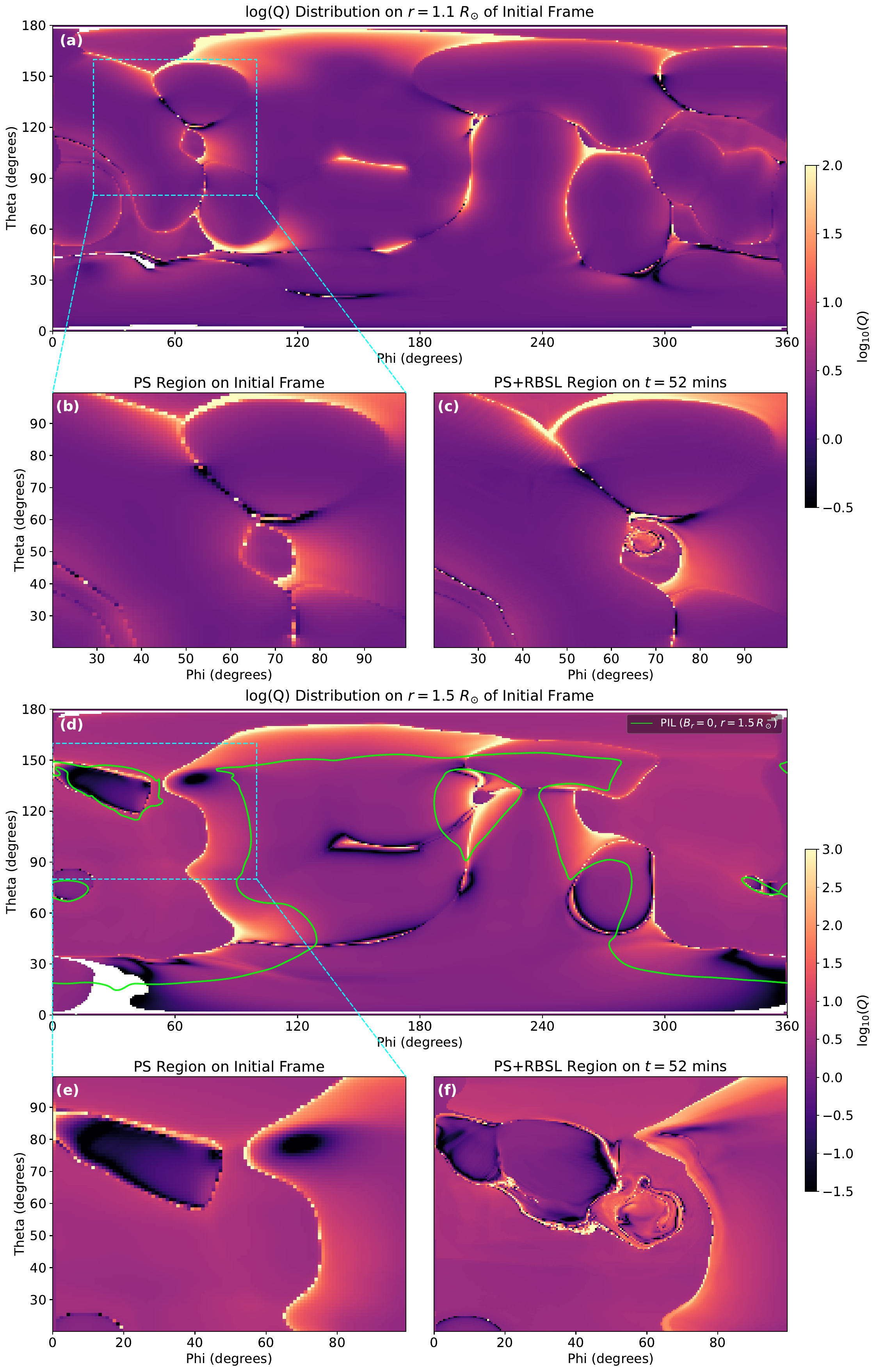}
    \caption{Distribution of the squashing factor $\log_{10}(Q)$ on spherical surfaces at two radial heights for the MHD simulation. (a) Synoptic $\log_{10}(Q)$ map at $r = 1.10\,R_{\odot}$ for the initial solar wind background. The cyan dashed rectangle marks the region of interest shown in panels (b) and (c). (b)--(c) Zoom-in views of the pseudo-streamer (PS) region at $r = 1.10\,R_{\odot}$ for the initial state and at $t = 52$ minutes, respectively, illustrating the formation and evolution of the QSL structure associated with the erupting MFR. (d) Same as (a) but at $r = 1.50\,R_{\odot}$ for the initial state; the cyan dashed rectangle indicates the sub-region shown in panels (e) and (f). The lime line displays the contour of the PIL at this height. (e)--(f) Zoom-in views of the PS region at $r = 1.50\,R_{\odot}$ for the initial state and at $t = 52$ minutes, respectively. The colorbars indicate the range of $\log_{10}(Q)$.}
    \label{fig:08QSL}
\end{figure*}

Furthermore, we then examine the quasi-separatrix layers \citep[QSLs;][]{Priest1995QSL} distribution to describe the magnetic topology and its temporal evolution during the eruption in Figure~\ref{fig:08QSL}. We use the CuQSL code\footnote{\url{https://github.com/gychen-NJU/CuQSL}}\citep{chen_cuqsl_2025}, which computes the distribution of QSLs in magnetic field data with CUDA acceleration, to calculate the QSL distribution in the simulation and further analyze the evolution of the magnetic topology during the flux-rope eruption in the MHD simulation. 

QSLs are regions where the connectivity of neighboring field lines changes rapidly in three-dimensional magnetic field \citep{Priest1995QSL, Demoulin1996QSL}, typically identified by large values of the squashing factor $Q$, and are widely used to characterize magnetic topology and possible sites of three-dimensional magnetic reconnection \citep{Janvier2013standard_flare, Janvier2016QSL_Xflare}. Moreover, by computing QSL distributions on selected outer surfaces, one can infer the large-scale topology of the open corona, including the location of the HCS and the high-$Q$ arcs associated with pseudostreamers and narrow open-field corridors \citep{antiochos2011solarwind, Titov2011ApJtopology}. In the S-web, these separatrix and quasi-separatrix structures are closely related to the source regions and latitudinal extension of the slow solar wind, because interchange reconnection along them can release closed-coronal plasma into the heliosphere \citep{Cranmer2017SSRvAmbientSolarWind}. 

The QSL distributions on the bottom boundary and selected spherical surface $r=1.5~R_\odot$ are displayed in Figure~\ref{fig:08QSL}. Figure~\ref{fig:08QSL}(a) displays the logarithmic squashing factor $\mathrm{log}_{10}Q$ distributions near the bottom surface of the global magnetic field model at $r=1.10~R_\odot$ as a synoptic map with the horizontal axis representing the longitude and the vertical axis representing the latitude. There are multiple pseudo-streamers and streamers at this initial stage, whose boundaries are traced by narrow high-$Q$ structures. These high-$Q$ features outline the complex open-closed magnetic topology and indicate the connectivity transition between streamer or pseudo-streamer domains and the surrounding open field. Figures~\ref{fig:08QSL}(b) and (c) present zoomed-in views of the MFR source region, showing the QSL distribution in the initial background field and that at the later stage after the embedded MFR has erupted, respectively. From Figure~\ref{fig:08QSL}(b), the pseudo-streamer region is outlined by a closed high-$Q$ structure on the low coronal spherical surface, suggesting the footprint of a dome-like separatrix or QSL boundary. In combination with the magnetic topology at larger heights in Figures~\ref{fig:initial02}(a) and (b), this closed high-$Q$ pattern is consistent with the pseudo-streamer configuration in the model. Compared with the initial state, the QSL map at $t=52$ minutes shows a newly formed enclosed high-$Q$ feature on one side of the pseudo-streamer region in Figure~\ref{fig:08QSL}(c), suggesting a topological response to the eruption of the MFR. 

On the $r=1.50~R_\odot$ surface, the QSL distribution largely aligns with the polarity inversion line (PIL) of $B_r$. It indicates that the magnetic field becomes open in most of the spherical region, except for the belt along the PIL \citep{Titov2011ApJtopology}. This pattern becomes more evident as the radial distance increases. This PIL traces the polarity boundary of the streamer belt, which evolves outward into the HCS. However, at this height, the eruptive MFR destroys the original QSL network, especially the open field lines enveloped by the small-region PIL, which is zoomed-in in Figures~\ref{fig:08QSL}(e) before eruption, and (f) after eruption. This also implies that the eruption mainly perturbs the overlying pseudo-streamer topology and its associated open-field connectivity, indicating the possibility of interchange reconnection happening \citep{Pellegrin2023PStreamer}. Interchange reconnection between open and closed magnetic flux has been widely discussed as an important process for plasma release at coronal-hole or pseudo-streamer boundaries and as a possible contributor to the slow solar wind \citep{fisk2003solarwind, Pellegrin2023PStreamer, Subramanian2010interchange}. It is therefore inferred that the coupling between the erupting MFR and the magnetic configuration shaped by the solar wind could possibly affect the magnetic topology and the origin of solar-wind plasma released into interplanetary space.

\section{Summary and Discussions} \label{sec:discussions}

In this work, we perform a successful data-constrained MHD simulation of an observed quiescent filament eruption in a realistic global coronal environment established with the background solar wind. The MHD simulation captures the early rise, expansion, and lateral deflection of the filament eruption in the solar-wind-shaped inner corona. Within \(3.5\,R_\odot\), the simulation also reproduces a three-part density structure, the formation of current sheets, and changes in the surrounding pseudostreamer topology. The main results of this simulation can be summarized as follows.

\begin{itemize}
    \item We construct the global corona at the time of the filament eruption using our MHD relaxation model including solar wind effects in Figure~\ref{fig:initial01}. Real-time magnetograms from SDO/HMI are used to compute the initial Outflow field, a Parker solar wind profile based on Lambert functions is prescribed, and physically coherent boundary conditions are applied and tested. After one million iterations of MHD relaxation, the global corona reaches a steady state, with clear changes in the magnetic field and other thermodynamic quantities. In the source region of the filament eruption, a pseudo-streamer magnetic configuration develops together with a relatively slow background solar wind. This provides a self-consistent and realistic background for subsequent MFR eruption simulation.
    \item The magnetic configuration and plasma distribution of the eruptive filament are constructed through the RBSL method and the insertion of dense, cool plasma into the rope to represent the filament material in Figure~\ref{fig:initial02}. The parameters of the RBSL MFR are constrained by multi-viewpoint observations, including its footpoint positions, geometry, and magnetic flux. This setup provides an observation-constrained and physically structured pre-eruptive configuration for investigating the subsequent filament eruption in the global coronal environment.
    \item The filament subsequently erupts in the MHD simulation, reproducing the main observed morphological and kinematic features in Figures~\ref{fig:04maglines} and \ref{fig:05variables}. The mean rise velocity of the simulated filament material is approximately 278 km s\(^{-1}\), which is broadly comparable to the observed value in Figure~\ref{fig:06time_distance}. This velocity is constrained by both the background field and the mass of the embedded filament material. The eruption also exhibits a clear three-part structure, together with radial rise, expansion, and a slight change in orientation within the corona shaped by the solar wind. The comparative simulations further highlight the dominant confining effect of the ambient coronal magnetic field on the early eruption kinematics.
    \item Magnetic reconnection signatures and topological features of the erupting filament are analyzed through the distributions of current density, $|\mathbf{J}|/|\mathbf{B}|$, and the QSLs calculated with CuQSL in Figures~\ref{fig:07joverb} and \ref{fig:08QSL}. The results show that the eruption drives strong current-sheet formation beneath the MFR and enveloped around the null point of the pseudo-streamer and MFR system. Potentially, there are local tearing/plasmoids forming, which arises the necessity of detailed check of magnetic reconnections. Moreover, the eruption also drives substantial restructuring of the surrounding magnetic topology, indicating a coupled evolution of the MFR and the pseudo-streamer system.
\end{itemize}

A key advantage of the present numerical setup is the combination of a global coronal domain with AMR, which allows us to resolve both the large-scale magnetic configuration and the fine structures developing during the eruption \citep{keppens2021mpi,rony2023mpi}. In particular, the pseudo-streamer configuration established under solar wind conditions provides a physically consistent magnetic and plasma environment for investigating the rise, expansion, and topological evolution of the MFR \citep{rice2021global,perri2023coconut2,linan2023self}.

The comparative simulations highlight the dominant role of the ambient coronal magnetic field in regulating the early eruption kinematics, with a secondary direct influence expected from the relatively slow solar wind flow \citep{Sachdeva2015,Sachdeva2017}. The radial rise, expansion, and lateral motion of the MFR reflect its interaction with the surrounding open and closed magnetic fields and ambient plasma flows \citep{wang2014CMEdeflection,fan2024data,Cai2025MHDmodeling,guo2024modeling}. The importance of the ambient magnetic configuration is also consistent with the results of \citet{Sachdeva2026}, who found that identical prescribed MFR parameters can yield different CME kinematics and propagation directions under different background magnetic configurations.

Furthermore, the eruption of the filament drives a coupled reconstruction of the MFR and its surrounding coronal field, producing complex magnetic reconnection patterns and modifying the pre-eruptive QSL structure \citep{Titov2011ApJtopology}. First, the distributions of current density and $|\mathbf{J}/\mathbf{B}|$ in Figure~\ref{fig:07joverb} indicate that the reconnection signatures arise through the combined evolution of the flare-related current sheet and the interaction between the inserted RBSL MFR and the surrounding pseudo-streamer configuration. Second, the QSL analysis shows that the topological response to the eruption can be calculated through separatrix computation on different heights. Near the lower boundary, the erupting MFR produces localized topological signatures near its footpoints, forming a dome-shaped separatrix in Figures~\ref{fig:08QSL}(b) and (c). On the higher surface, the original S-Web near the PIL is substantially reorganized after the MFR erupts, disturbing the original boundary of the outer and overlying open field lines of the pseudo-streamer and injecting additional helicity and twist into the surrounding magnetic system \citep{Titov2002QSL,wyper2024model}.

The present MHD simulation provides a useful framework for capturing the large-scale evolution of the filament eruption, while also pointing to several directions for further improvement. First, the pre-eruptive MFR is embedded through the RBSL method in a non-equilibrium state, which enables an observation-constrained initialization of the erupting structure. Future developments can further incorporate self-consistent flux-rope formation through a long-term energization process \citep{Aulanier2010MFR,2023ApJ...942L..41W,Xing2024initiation_CME,2024ApJ...961..140G,2025ApJ...982..115W}, so that the buildup of magnetic free energy and the internal structure of the MFR can be described more directly \citep{guo2024review}. Second, the heating and acceleration of the solar wind are treated here through a simplified polytropic index \citep{keppens1999polytropic,perri2023coconut2}, which supports the construction of the global background but still leaves room for more realistic thermodynamics. Further extensions including thermal conduction, radiative cooling, turbulence, and Alfv\'en-wave-related and kink-wave uniturbulence heating \citep{van2010awsom,Van2025uawsom,Mcmurdo2026uawsom} will help improve the plasma and radiation properties of the modeled eruption. Specifically, these processes would provide a more self-consistent description of energy transport and deposition in both the background solar wind and the erupting plasma. They can modify the temperature, density, and pressure evolution, thereby improving the modeled solar wind acceleration and enabling more physically meaningful synthetic radiative diagnostics of the eruption. Third, the present simulation domain extends to $3.5~R_\odot$, which is well suited for examining the early coronal evolution of the eruption. Future work can extend this modeling chain toward heliospheric and interplanetary scales by coupling with ICARUS within the AMRVAC framework \citep{verbeke2022icarus, Baratashvili2025}.

\acknowledgments

We sincerely thank the anonymous referee for providing valuable comments, which have significantly enhanced the clarity and interpretation of our results. Y.H.L. thanks Yuhao Zhou for valuable and stimulating discussions on this work. The observational data are provided courtesy of NASA/SDO and the AIA and HMI science teams. Y.H.L., Y.G., J.H.G., and M.D.D. are supported by the National Key R\&D Program of China (2022YFF0503004), NSFC (12333009), and the Fundamental Research Funds for the Central Universities (KG202506). L.F is supported by the Strategic Priority Research Program of the Chinese Academy of Sciences (XDB0560000), National Key R\&D Program of China (2022YFF0503003), China's Space Origins Exploration Program. R.K. acknowledges funding from Internal KU Leuven funds in project UnderRadioSun (C16/24/010) and from FWO project Helioskill (G0B9923N). The numerical simulations are performed in the High Performance Computing Center (HPCC) at Nanjing University.


\bibliography{solar_wind}

\end{document}